\documentclass[pdflatex,sn-basic,iicol]{sn-jnl}

\usepackage{amsmath,amssymb}
\usepackage{bm}
\usepackage{booktabs}
\usepackage[caption=false]{subfig}
\usepackage{comment}
\usepackage{balance}

\theoremstyle{thmstyleone}
\newtheorem{proposition}{Proposition}

\begin{document}

\title{Quantum Information Geometry under Quantum Channels for Kernel Learning}

\author*[1]{\fnm{Anders M.} \sur{Buvarp}}
\email{anders.buvarp@ntnu.no}

\author[1,2]{\fnm{Stefan} \sur{Werner}}
\email{stefan.werner@ntnu.no}

\affil*[1]{\orgdiv{Department of Electronic Systems},
  \orgname{Norwegian University of Science and Technology},
  \orgaddress{\city{Trondheim}, \country{Norway}}}

\affil[2]{\orgname{Aalto University},
  \orgaddress{\country{Finland}}}

\abstract{Quantum feature maps embed classical data into quantum states whose distinguishability is altered by noise. We investigate how channel-dependent quantum information geometry influences kernel-based classification using parameterized qutrit representations. We compare feature maps optimized for kernel alignment, local quantum Fisher information (QFI) preservation, and class discriminative state distinguishability under depolarizing, dephasing, and mixed quantum channels. We show how a channel reshapes the centered kernel through a quadratic form on the traceless operator space. Under depolarization, the relative QFI objective is independent of the feature map parameters, whereas kernel alignment is not. Using exact density matrix simulation, channel-aware optimization improves test balanced accuracy by 0.24 percentage points on average under anisotropic channels, while a classical radial basis function kernel remains more accurate. In pilot experiments with a fixed optimization budget, maximizing relative QFI preservation or class mean trace distance gives lower mean accuracy than kernel alignment. These findings indicate that preserving quantum information differs from preserving information relevant to classification, and they clarify the limitations of local and global quantum distinguishability as learning objectives.}


\maketitle

\section{Introduction}
\label{sec:introduction}

Quantum machine learning uses parameterized quantum states to represent classical data and exploit quantum state distinguishability for learning tasks. In quantum kernel methods, classical inputs are mapped to quantum states, and pairwise state overlaps define the kernel used for classification. Physical noise alters these states and their distinguishability, potentially changing the effectiveness of the resulting representation.

Quantum Fisher information (QFI)~\citep{Braunstein1994} characterizes local sensitivity to changes in the encoded variables, whereas trace distance quantifies global distinguishability between quantum states. However, neither quantity necessarily measures the information most relevant to classification. A feature map may preserve local sensitivity or separate class averaged quantum states without producing a kernel that effectively distinguishes individual samples according to their labels.

Quantum information geometry provides a framework for characterizing the distinguishability of parameterized quantum states. The QFI defines a local statistical metric through the sensitivity of quantum states to parameter variations~\citep{Braunstein1994}. This geometric perspective has been applied to the optimization of parameterized quantum circuits~\citep{Stokes2020} and to the analysis of Fisher information under quantum noise~\citep{Meyer2021}. However, geometric sensitivity to input variations need not coincide with the distinctions required for supervised classification. This motivates examining whether QFI preservation under quantum channels translates into improved quantum kernel learning.

Quantum kernel methods use quantum states as feature representations for classical machine learning. \cite{Havlicek2019}  demonstrated supervised classification using quantum feature spaces, while~\cite{Schuld2019} established the connection between quantum feature maps and classical kernel methods. This connection was further developed by~\cite{Schuld2021}, who showed how supervised quantum models can be interpreted through their associated kernels. Consequently, the choice of quantum feature map determines which relationships between classical inputs are represented by the kernel.

Kernel alignment provides a supervised criterion for assessing how well a kernel represents the class-label structure. Introduced by \cite{Cristianini2001}, kernel target alignment measures the agreement between a kernel matrix and a target kernel derived from the labels. We use the centered form studied by \cite{Cortes2012}. For class average states, \cite{Lloyd2020} proposed training quantum embeddings to maximize their trace or Hilbert--Schmidt distance, which is closely related to the class-discriminative criteria considered here. In quantum kernel learning, \cite{Hubregtsen2022} used kernel target alignment to optimize parameterized quantum feature maps under realistic noise conditions. This provides a task-dependent training objective against which alternative geometric criteria, including QFI preservation and class average state distinguishability, can be evaluated.

The performance of a quantum kernel classifier depends on both the feature map and the statistical properties of the training data. \cite{Huang2021} investigated the role of data in quantum machine learning and demonstrated that classical learning methods can remain competitive even when quantum models are available. Therefore, improved quantum state distinguishability alone does not establish improved classification performance. The relationship between the geometry of the encoded quantum states and the resulting classifier must be evaluated for the learning task under consideration.

The effectiveness of quantum kernel methods also depends
on the inductive bias of the feature representation.
\cite{Kubler2021} analyzed the spectral properties of
quantum kernels and their implications for generalization.
Experimental investigations have demonstrated quantum
kernel classification on noisy quantum processors
\citep{Peters2021}, while \cite{Jerbi2023} identified
limitations of kernel-based quantum learning relative
to alternative parameterized quantum models.
These findings emphasize that the geometric structure
of a quantum feature space must be evaluated in relation
to the learning task and the physical implementation.
\begin{figure}[t]
\centering
\includegraphics[width=\linewidth]{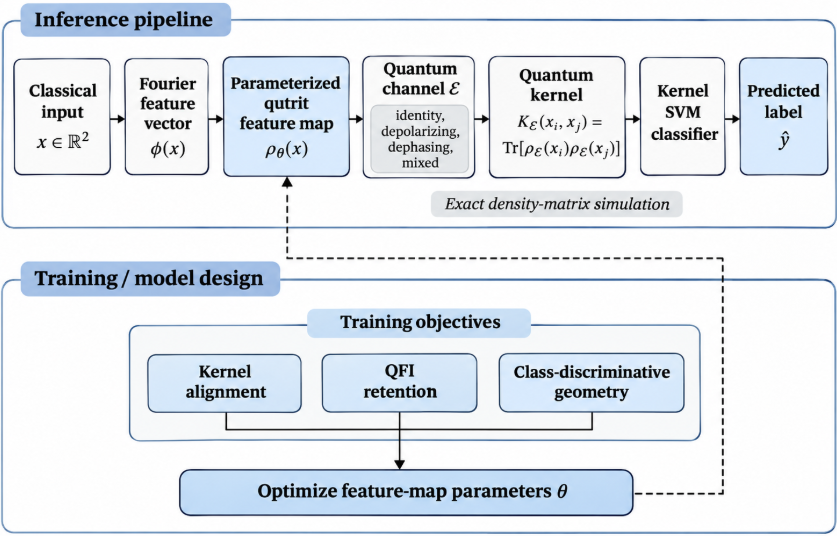}
\caption{System model. Classical inputs are encoded into
parameterized qutrit states and passed through quantum channels.
The resulting Hilbert--Schmidt kernel is used for classification~\citep{Schuld2021}.
Feature map parameters are optimized using kernel alignment,
QFI preservation, or class discriminative geometry. Kernel
evaluation uses exact density matrix simulation.}
\label{fig:qml_system}
\end{figure}

In practical quantum systems, the encoded states are transformed by quantum channels before they are measured. These channels modify the distinguishability between quantum states and, consequently, the kernel matrix used for classification. Isotropic noise may reduce distinguishability uniformly, whereas anisotropic noise can affect different state-space directions differently. This motivates the use of channel-dependent quantum information geometry when designing and evaluating quantum feature maps. In particular, local sensitivity described by QFI and global separation between class average states provide geometric quantities that can be compared with kernel alignment and classification accuracy.

\cite{Wang2021Q} investigated quantum kernel learning under system noise and finite measurement sampling. Their results show that noise and limited measurement resources can eliminate the learning advantage of quantum kernels. These findings motivate the study of channel-dependent kernel geometry and its relationship to classification performance.

Recent work has further examined the limitations of quantum
kernel methods under noise. \cite{Thanasilp2024} showed
that quantum kernels can exhibit exponential concentration
arising from feature-map expressivity, entanglement,
measurement strategies, and noise. Such concentration
can make kernel entries difficult to distinguish with
finite measurement resources and impair learning.
These results motivate studying how quantum channels
transform the kernel representation itself. In contrast
to analyses of concentration in larger quantum systems,
we examine the directional deformation of qutrit
Hilbert--Schmidt kernels~\citep{Schuld2021} and its relationship to
classification performance under exact kernel evaluation.

\cite{Wang2021} demonstrated that noise can induce barren plateaus in variational quantum algorithms, where gradients can vanish exponentially with increasing system size under sufficiently deep noisy circuits. This presents an additional difficulty for training parameterized quantum models under noise.

Fig.~\ref{fig:qml_system} illustrates the proposed quantum kernel
learning system. Classical inputs are encoded into parameterized
qutrit states and transformed by a quantum channel~\citep{Bengtsson2017}. The resulting
density matrices define the kernel used for classification.
During training, the feature map parameters are optimized using
kernel alignment, QFI preservation, or class-discriminative geometry.
We evaluate these objectives using exact density matrix simulations
to investigate how channel-dependent quantum information geometry
affects classification performance.

In related work, \cite{AndersBERG} investigated quantum information geometry and state trajectories under quantum channels. In this work, we investigate channel-dependent quantum information geometry for kernel classification using parameterized qutrit feature maps. We consider depolarizing, dephasing, and mixed quantum channels and compare training objectives based on kernel alignment, local 
QFI preservation, and class separation based on trace distance. Our numerical results show that channel-aware optimization improves test balanced accuracy over reference-channel training by $0.24$ percentage points on average under anisotropic channels, while a classical radial basis function kernel remains more accurate. In pilot experiments with a fixed optimization budget, kernel alignment gives higher mean accuracy than objectives based on relative QFI or class average distinguishability. These findings identify important differences between quantum information preservation and classification performance and motivate further analysis of how quantum channels reshape the geometry of learning representations.

\section{Mathematical Problem Formulation}
\label{sec:problem}

We consider supervised binary classification in which classical input
vectors are encoded into parameterized quantum states and subsequently
transmitted through a quantum channel. The resulting density matrices
define a quantum kernel used for classification. Our objective is to
characterize how channel-induced changes in quantum state
distinguishability affect the kernel representation and its ability to
separate classes. We formulate the quantum feature map, channel model,
and kernel classifier before introducing the geometric quantities used
to evaluate and optimize the representation.

\subsection{Quantum Feature Map and Channel Model}
\label{subsec:feature_map}

Let $\mathcal{D}=\{(\bm{x}_i,y_i)\}_{i=1}^{N}$ denote a labeled
dataset, where $\bm{x}_i\in\mathbb{R}^{m}$ is a classical input
vector and $y_i\in\{-1,+1\}$ is its class label. 
We consider $m=2$ and encode each input into a pure
qutrit state $|\psi_{\bm{\theta}}(\bm{x})\rangle
\in\mathbb{C}^{3}$~\citep{Bertlmann2008}, where
$\bm{\theta}$ denotes the trainable parameters
of the quantum feature map.
We parameterize the qutrit state as
\begin{equation}
|\psi_{\bm{\theta}}(\bm{x})\rangle
=
\begin{bmatrix}
\cos\alpha(\bm{x})\\
\sin\alpha(\bm{x})\cos\beta(\bm{x})
e^{j\phi_1(\bm{x})}\\
\sin\alpha(\bm{x})\sin\beta(\bm{x})
e^{j\phi_2(\bm{x})}
\end{bmatrix},
\label{eq:qml_qutrit_state}
\end{equation}
where $\alpha$, $\beta$, $\phi_1$, and $\phi_2$ are real-valued
functions of $\bm{x}$ determined by $\bm{\theta}$. The state
satisfies
$\langle\psi_{\bm{\theta}}(\bm{x})|
\psi_{\bm{\theta}}(\bm{x})\rangle=1$.

For the standardized input $\bm{x}=(a,b)^{\mathsf T}$, we define
the Fourier feature vector
\begin{align}
\bm{\varphi}(\bm{x})= \bigl[&1,\ a,\ b,\ \sin a,\ \cos a,\ \sin b, \cos b,\nonumber\\ &\sin 2a,\ \cos 2a,\ \sin 2b,\ \cos 2b
\bigr]^{\mathsf T}.
\label{eq:qml_fourier_features}
\end{align}
The four intermediate coordinates are
\begin{equation}
\bm{z}(\bm{x})=\bm{W}\bm{\varphi}(\bm{x}),
\qquad
\bm{W}\in\mathbb{R}^{4\times11},
\label{eq:qml_feature_parameters}
\end{equation}
where $\bm{W}$ contains 44 trainable parameters. The
population angles are defined as
\begin{align}
\alpha(\bm{x}) &=
m_0+\left(\frac{\pi}{2}-2m_0\right)\sigma(z_0),\\
\beta(\bm{x}) &=
m_0+\left(\frac{\pi}{2}-2m_0\right)\sigma(z_1),
\end{align}
where $\sigma(t)=(1+e^{-t})^{-1}$ and $m_0=0.12$.
The relative phases are
\begin{equation}
\phi_1(\bm{x})=z_2,\qquad
\phi_2(\bm{x})=z_3.
\end{equation}
The sigmoid argument is clipped to $[-40,40]$ for numerical
stability, keeping the population angles within the
intended interval $(m_0,\pi/2-m_0)$.

The encoded density matrix is
\begin{equation}
\rho_{\bm{\theta}}(\bm{x})
=
|\psi_{\bm{\theta}}(\bm{x})\rangle
\langle\psi_{\bm{\theta}}(\bm{x})|.
\label{eq:qml_reference_density}
\end{equation}
We model quantum noise by a completely positive and
trace-preserving map $\mathcal{E}$ acting on the encoded state,
such that
\begin{equation}
\rho_{\bm{\theta},\mathcal{E}}(\bm{x})
=
\mathcal{E}\bigl(
\rho_{\bm{\theta}}(\bm{x})
\bigr).
\label{eq:qml_noisy_density}
\end{equation}
We consider the qutrit depolarizing channel~\citep{Bengtsson2017}
\begin{equation}
\mathcal{D}_{p}(\rho)
=
(1-p)\rho+\frac{p}{3}\bm{I}_3,
\qquad 0\leq p\leq1,
\label{eq:qml_depolarizing}
\end{equation}
and dephasing channel~\citep{Bengtsson2017}
\begin{equation}
\mathcal{Z}_{\eta}(\rho)
=
\eta\rho+
(1-\eta)\operatorname{diag}(\rho),
\qquad 0\leq\eta\leq1.
\label{eq:qml_dephasing}
\end{equation}
Depolarization contracts all traceless state components
uniformly, whereas dephasing attenuates off-diagonal
coherences while preserving the diagonal populations.

To examine channels with different directional contraction
properties, we also consider the convex mixture
\begin{equation}
\mathcal{E}_{\lambda,p,\eta}(\rho)
=
(1-\lambda)\mathcal{D}_{p}(\rho)
+\lambda\mathcal{Z}_{\eta}(\rho),
\qquad 0\leq\lambda\leq1.
\label{eq:qml_mixed_channel}
\end{equation}
Since both constituent maps are completely positive and
trace-preserving, their convex mixture is also a valid quantum
channel. The parameter $\lambda$ controls the relative
contributions of depolarization and dephasing, while $p$ and
$\eta$ determine their respective strengths.

These channels provide controlled conditions for evaluating
how isotropic and direction-dependent quantum noise affect
the geometry of the encoded states and the resulting
classification performance.

\subsection{Quantum Kernel and Channel Induced Geometry}
\label{subsec:quantum_kernel}

The quantum feature map defines a similarity measure between classical
inputs through the Hilbert--Schmidt inner product of their encoded
density matrices~\citep{Schuld2019}. For a quantum channel $\mathcal{E}$, we define
\begin{equation}
K_{\bm{\theta},\mathcal{E}}(\bm{x},\bm{x}')
=
\operatorname{Tr}\left[
\rho_{\bm{\theta},\mathcal{E}}(\bm{x})
\rho_{\bm{\theta},\mathcal{E}}(\bm{x}')
\right].
\label{eq:qml_kernel}
\end{equation}
The kernel is real, symmetric, and positive semidefinite because
it is the inner product of density matrices in Hilbert--Schmidt
operator space~\citep{Schuld2021}. In the absence of noise, the encoded states are
pure, and the kernel reduces to
\begin{equation}
K_{\bm{\theta},\mathcal{I}}(\bm{x},\bm{x}')
=
\left|
\langle\psi_{\bm{\theta}}(\bm{x})|
\psi_{\bm{\theta}}(\bm{x}')\rangle
\right|^2,
\label{eq:qml_reference_kernel}
\end{equation}
where $\mathcal{I}$ denotes the identity channel.
We first consider the effect of depolarization. Substituting
\eqref{eq:qml_depolarizing} into \eqref{eq:qml_kernel} gives
\begin{align}
K_{\bm{\theta},\mathcal{D}_p}(\bm{x},\bm{x}')
&=
\operatorname{Tr}\Bigl[
\bigl((1-p)\rho+\tfrac{p}{3}\bm{I}_3\bigr)
\nonumber\\
&\qquad\quad\times
\bigl((1-p)\rho'+\tfrac{p}{3}\bm{I}_3\bigr)
\Bigr]
\nonumber\\
&=
(1-p)^2 K_{\bm{\theta},\mathcal{I}}(\bm{x},\bm{x}')
\nonumber\\
&\qquad+
\frac{1-(1-p)^2}{3}.
\label{eq:qml_depolarizing_kernel}
\end{align}
where $\rho=\rho_{\bm{\theta}}(\bm{x})$ and
$\rho'=\rho_{\bm{\theta}}(\bm{x}')$.
Thus, depolarization applies a uniform positive scaling and
a constant offset to the reference  kernel.

For a dataset of $N$ samples, let $\bm{K}_{\mathcal E}\in\mathbb{R}^{N\times N}$ denote the Gram matrix~\citep{Gram1883,Scholkopf2002} with entries $[\bm{K}_{\mathcal E}]_{ij}=K_{\bm{\theta},\mathcal E}(\bm{x}_i,\bm{x}_j)$, and define the centering matrix
\begin{equation}
\bm{H}
=
\bm{I}_N-\frac{1}{N}\bm{1}\bm{1}^{\mathsf T}.
\label{eq:qml_centering}
\end{equation}
Since $\bm{H}\bm{1}=\bm{0}$, we obtain
\begin{equation}
\bm{H}\bm{K}_{\mathcal{D}_p}\bm{H}
=
(1-p)^2
\bm{H}\bm{K}_{\mathcal{I}}\bm{H}.
\label{eq:qml_depolarizing_centered}
\end{equation}
Consequently, normalized centered kernel alignment is
invariant under depolarization for $0\leq p<1$, provided
the centered reference  kernel is nonzero. This identity
explains why reference trained and depolarizing-channel-trained
feature maps yield equivalent alignment objectives in
our numerical experiments.

To characterize anisotropic channel effects, we represent
a qutrit density matrix using an orthonormal Hermitian
operator basis $\{B_a\}_{a=0}^{8}$, where
$B_0=\bm{I}_3/\sqrt{3}$ and
$\operatorname{Tr}(B_aB_b)=\delta_{ab}$~\citep{Bengtsson2017,Bertlmann2008}. We write
\begin{equation}
\rho_{\bm{\theta}}(\bm{x})
=
\frac{\bm{I}_3}{3}
+\sum_{a=1}^{8}r_a(\bm{x})B_a,
\label{eq:qml_operator_expansion}
\end{equation}
where $\bm{r}(\bm{x})\in\mathbb{R}^{8}$
contains the traceless state coordinates.

A quantum channel transforms these coordinates as
\begin{equation}
\bm{r}_{\mathcal{E}}(\bm{x})
=
\bm{T}_{\mathcal{E}}\bm{r}(\bm{x})
+\bm{t}_{\mathcal{E}},
\label{eq:qml_channel_affine}
\end{equation}
where $\bm{T}_{\mathcal{E}}\in\mathbb{R}^{8\times8}$ describes the action on traceless operators and
$\bm{t}_{\mathcal{E}}\in\mathbb{R}^{8}$ accounts for the shift introduced by nonunital channels. Substituting \eqref{eq:qml_channel_affine} into \eqref{eq:qml_kernel} yields
\begin{align}
K_{\bm{\theta},\mathcal{E}}(\bm{x},\bm{x}')
&= \frac{1}{3}
+\left(
\bm{T}_{\mathcal{E}}\bm{r}(\bm{x})
+\bm{t}_{\mathcal{E}}
\right)^{\mathsf T}
\nonumber\\
&\quad\times
\left(
\bm{T}_{\mathcal{E}}\bm{r}(\bm{x}')
+\bm{t}_{\mathcal{E}}
\right).
\label{eq:qml_general_channel_kernel}
\end{align}
For the unital channels considered here,
$\bm{t}_{\mathcal{E}}=\bm{0}$, giving
\begin{align}
K_{\bm{\theta},\mathcal{E}}(\bm{x},\bm{x}')
&= \frac{1}{3}
+ \bm{r}(\bm{x})^{\mathsf T}
\bm{G}_{\mathcal{E}}
\bm{r}(\bm{x}'), \nonumber\\
\bm{G}_{\mathcal{E}}
&= \bm{T}_{\mathcal{E}}^{\mathsf T}
\bm{T}_{\mathcal{E}}.
\label{eq:qml_channel_kernel_metric}
\end{align}
The symmetric positive semidefinite matrix
$\bm{G}_{\mathcal{E}}$ determines how the quantum channel
weights different directions in the traceless operator
space when constructing the kernel.

For depolarization,
$\bm{T}_{\mathcal{D}_p}=(1-p)\bm{I}_8$, so that
\begin{equation}
\bm{G}_{\mathcal{D}_p}
=
(1-p)^2\bm{I}_8.
\label{eq:qml_depolarizing_operator_metric}
\end{equation}
All traceless directions therefore undergo identical
contraction.

For dephasing, we use an operator basis with two diagonal and six off-diagonal traceless elements. The channel acts as
\begin{equation}
\bm{T}_{\mathcal{Z}_{\eta}}
=
\operatorname{diag}
\left(
1,1,\eta,\eta,\eta,\eta,\eta,\eta
\right),
\label{eq:qml_dephasing_operator}
\end{equation}
up to the ordering of the basis elements. Consequently,
\begin{equation}
\bm{G}_{\mathcal{Z}_{\eta}}
=
\operatorname{diag}
\left(
1,1,\eta^2,\eta^2,\eta^2,
\eta^2,\eta^2,\eta^2
\right).
\label{eq:qml_dephasing_operator_metric}
\end{equation}
Unlike depolarization, dephasing preserves diagonal
population differences while suppressing coherence
differences.

For the mixed channel
$\mathcal{E}_{\lambda,p,\eta}$, the corresponding
operator transformation is
\begin{equation}
\bm{T}_{\lambda,p,\eta}
=
(1-\lambda)(1-p)\bm{I}_8
+\lambda\bm{T}_{\mathcal{Z}_{\eta}},
\label{eq:qml_mixed_operator}
\end{equation}
with
$\bm{G}_{\lambda,p,\eta}
=
\bm{T}_{\lambda,p,\eta}^{\mathsf T}
\bm{T}_{\lambda,p,\eta}$.
These expressions show that the channel modifies the
quantum kernel by changing the relative contributions
of different state-space coordinates. In particular,
anisotropic channels do not generally produce a uniform
scaling of the centered Gram matrix. Their effect depends
on the orientation of the encoded states relative to the
directions preserved or suppressed by the channel.

The matrix $\bm{G}_{\mathcal{E}}$ characterizes the
channel-induced Hilbert--Schmidt kernel geometry.
It is distinct from the QFI metric,
which characterizes local statistical distinguishability
of parameterized quantum states. We examine the
relationship between these quantities and classification
performance in the following sections.

\subsection{Learning Objectives}
\label{subsec:learning_objectives}

We consider several objectives for optimizing the quantum
feature map parameters $\bm{\theta}$. These objectives
measure different properties of the quantum representation, that is,
kernel alignment, local QFI preservation, and global
class distinguishability. All optimization objectives are computed using the training data. Validation data are used for model selection, and  test data are used to evaluate classification performance.

\subsubsection{Kernel Alignment}

Let $\bm{K}_{\bm{\theta},\mathcal{E}}$ denote the
training Gram matrix defined by
\eqref{eq:qml_kernel}, and let
$\bm{y}=[y_1,\ldots,y_N]^{\mathsf T}$ contain the
binary class labels. We define the label kernel as
\begin{equation}
\bm{Y}=\bm{y}\bm{y}^{\mathsf T}.
\label{eq:qml_label_kernel}
\end{equation}
Using the centering matrix $\bm{H}$ from
\eqref{eq:qml_centering}, the centered kernel and
label matrices are
\begin{equation}
\widetilde{\bm{K}}
=\bm{H}\bm{K}_{\bm{\theta},\mathcal{E}}\bm{H},
\qquad
\widetilde{\bm{Y}}=\bm{H}\bm{Y}\bm{H}.
\end{equation}
The normalized centered kernel-alignment objective is
\begin{equation}
J_{\mathrm{KA}}(\bm{\theta};\mathcal{E})
=
\frac{
\langle\widetilde{\bm{K}},\widetilde{\bm{Y}}\rangle_F
}{
\|\widetilde{\bm{K}}\|_F
\|\widetilde{\bm{Y}}\|_F
},
\label{eq:qml_alignment_objective}
\end{equation}
where
$\langle\bm{A},\bm{B}\rangle_F
=\operatorname{Tr}(\bm{A}^{\mathsf T}\bm{B})$
denotes the Frobenius inner product. The objective
rewards agreement between quantum state similarities
and the class-label structure. We maximize
$J_{\mathrm{KA}}$ with respect to $\bm{\theta}$.

\subsubsection{Quantum Fisher Information Preservation}

We next characterize the local sensitivity of the
encoded states to changes in the classical input.
Let
\begin{equation}
\bm{F}_{\mathcal{E}}(\bm{x})
=
[F_{\mathcal{E},jk}(\bm{x})]_{j,k=1}^{m}
\label{eq:qml_input_qfi}
\end{equation}
denote the symmetric logarithmic derivative (SLD)
QFI matrix with respect to
the input coordinates~\citep{Braunstein1994}.
For each coordinate $x_j$, the SLD operator
$L_j$ satisfies
\begin{equation}
\frac{\partial\rho_{\bm{\theta},\mathcal{E}}}
{\partial x_j}
=
\frac{1}{2}
\left(
L_j\rho_{\bm{\theta},\mathcal{E}}
+
\rho_{\bm{\theta},\mathcal{E}}L_j
\right),
\end{equation}
and the corresponding QFI entries are
\begin{equation}
F_{\mathcal{E},jk}
=
\operatorname{Re}
\operatorname{Tr}
\left[
\rho_{\bm{\theta},\mathcal{E}}L_jL_k
\right].
\label{eq:qml_sld_qfi}
\end{equation}
To quantify QFI preservation under the channel, we compare the channel-transformed QFI matrix with its reference counterpart $\bm{F}_0(\bm{x})$. Let
\begin{equation}
\bm{F}_0
=
\bm{U}_s\bm{\Lambda}_s\bm{U}_s^{\mathsf T}
\end{equation}
denote its eigendecomposition restricted to the
supported eigenspace. We define the whitening
operator
\begin{equation}
\bm{W}_s
=
\bm{U}_s\bm{\Lambda}_s^{-1/2}
\end{equation}
and the relative QFI matrix
\begin{equation}
\bm{R}_{\mathcal{E}}(\bm{x})
=
\bm{W}_s^{\mathsf T}
\bm{F}_{\mathcal{E}}(\bm{x})
\bm{W}_s.
\label{eq:qml_relative_qfi}
\end{equation}
The eigenvalues of $\bm{R}_{\mathcal{E}}$ quantify the directional QFI preserved by the channel relative to the supported eigenspace of the reference QFI matrix.

For a training set with full rank input QFI,
we define the mean QFI objective as
\begin{equation}
J_{\mathrm{QFI,mean}}
=
\frac{1}{Nm}
\sum_{i=1}^{N}
\operatorname{Tr}
\left[
\bm{R}_{\mathcal{E}}(\bm{x}_i)
\right],
\label{eq:qml_mean_qfi_objective}
\end{equation}
and the minimum relative QFI objective as
\begin{equation}
J_{\mathrm{QFI,min}}
=
\min_{1\leq i\leq N}
\lambda_{\min}
\left(
\bm{R}_{\mathcal{E}}(\bm{x}_i)
\right).
\label{eq:qml_min_qfi_objective}
\end{equation}
The first objective maximizes mean relative QFI, whereas the second maximizes the minimum relative QFI across the sampled inputs and directions.

Relative QFI preservation does not measure absolute
state distinguishability. We therefore guard against a
collapse of the encoding. During optimization, each relative
QFI objective $J$ is replaced by the score
\begin{equation}
S=
\begin{cases}
g\,J, & \text{if the map is admissible},\\
-1, & \text{otherwise},
\end{cases}
\label{eq:qml_guarded_score}
\end{equation}
where $g=\min(1,\,\tau/\tau_{\min},\,\kappa/\kappa_{\min})$. A map is
admissible if $\bm{F}_0(\bm{x}_i)$ has full rank for all $i$ and
$g>0$. Here, $\tau$ is the
median of $\operatorname{tr}\bm{F}_0(\bm{x}_i)$ over the sampled
inputs, and $\kappa$ is the fifth percentile of the smallest
eigenvalue of $\bm{F}_0(\bm{x}_i)$. The floors $\tau_{\min}$ and
$\kappa_{\min}$ are $5\%$ of the corresponding values for the initial
feature map, computed separately for the training and validation
inputs. For every map selected with a QFI-based objective in
Section~\ref{subsec:qml2_results}, the validation inputs satisfy
the rank condition with $g=1$, so the guard does not alter the
validation scores of these maps. Under the identity and
depolarizing channels, $J$ does not depend on $\bm{\theta}$, so
$S$ equals the same constant for every full-rank map with $g=1$.

We also consider a combined objective
\begin{equation}
J_{\mathrm{comb}}
=
\omega\,\frac{J_{\mathrm{KA}}+1}{2}
+
(1-\omega)J_{\mathrm{QFI,mean}},
\label{eq:qml_combined_objective}
\end{equation}
with $\omega=0.5$ in the experiments, where
$J_{\mathrm{QFI,mean}}$ is guarded in the same way.

\begin{figure*}[t]
\centering
\subfloat[Reference channel\label{fig:qml_geometry_reference}]
{\includegraphics[width=0.32\textwidth]{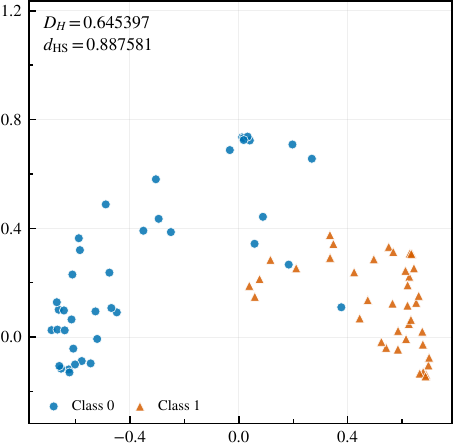}}
\hfill
\subfloat[Isotropic channel\label{fig:qml_geometry_isotropic}]
{\includegraphics[width=0.32\textwidth]{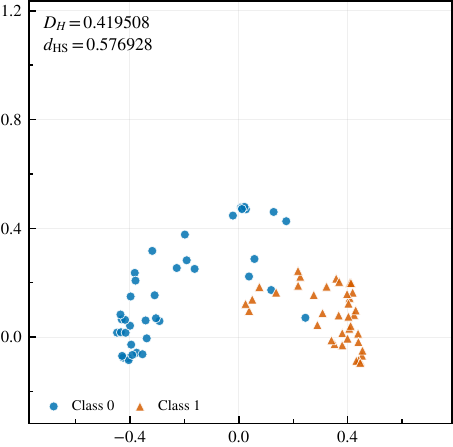}}
\hfill
\subfloat[Anisotropic channel\label{fig:qml_geometry_anisotropic}]
{\includegraphics[width=0.32\textwidth]{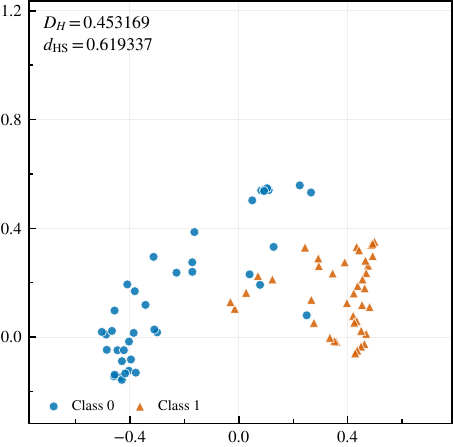}}
\caption{Channel induced deformation of quantum kernel geometry using a common two-dimensional PCA projection~\citep{Jolliffe2002}. (a) Reference identity channel. (b) Isotropic depolarizing channel with $p=0.35$. (c) Anisotropic dephasing channel with $\eta=0.5$. The first two principal components explain 77.28\% of the reference state variation. All panels use identical projection coordinates and axis limits. The states are the $80$ training inputs of one moons case, encoded by the kernel-alignment map trained under the identity channel. Classes $0$ and $1$ denote $y=-1$ and $y=+1$. The annotations report the class average trace distance $D_B$, labeled $D_H$ in the panels, and the Hilbert--Schmidt distance $d_{\mathrm{HS}}$ between the class average states, both computed from the full states.}
\label{fig:qml_geometry}
\end{figure*}

\subsubsection{Class Discriminative State Geometry}

To measure global distinguishability between classes,
we define the class-conditioned mean density matrices
\begin{equation}
\bar{\rho}_c
=
\frac{1}{N_c}
\sum_{i:y_i=c}
\rho_{\bm{\theta},\mathcal{E}}(\bm{x}_i),
\qquad c\in\{-1,+1\},
\label{eq:qml_class_means}
\end{equation}
where $N_c$ is the number of training samples
belonging to class $c$.
The between class trace distance is
\begin{equation}
D_B(\bm{\theta};\mathcal{E})
=
\frac{1}{2}
\left\|
\bar{\rho}_{+1}-\bar{\rho}_{-1}
\right\|_1,
\label{eq:qml_class_trace_distance}
\end{equation}
where $\|\cdot\|_1$ denotes the trace norm.
For equally likely classes, the minimum average
error probability for single-copy quantum state
discrimination is \citep{Helstrom1976}
\begin{equation}
P_e^*
=
\frac{1-D_B}{2}.
\label{eq:qml_helstrom_error}
\end{equation}
This expression describes optimal discrimination
between the class conditioned mean states. It
does not represent the classification error of
a kernel support vector machine.

We use the squared between class trace distance
as the first class discriminative objective:
\begin{equation}
J_H(\bm{\theta};\mathcal{E})
=
D_B^2(\bm{\theta};\mathcal{E}).
\label{eq:qml_helstrom_objective}
\end{equation}

The quantum kernel is defined by the Hilbert--Schmidt inner product of the channel-transformed density matrices in \eqref{eq:qml_kernel}. We also measure within-class variation using the Hilbert--Schmidt dispersion
\begin{equation}
V_W
=
\sum_{c\in\{-1,+1\}}
\pi_c\frac{1}{N_c}
\sum_{i:y_i=c}
\operatorname{Tr}
\left[
\left(
\rho_{\bm{\theta},\mathcal{E}}(\bm{x}_i)
-\bar{\rho}_c
\right)^2
\right],
\label{eq:qml_within_class_dispersion}
\end{equation}
where $\pi_c=N_c/N$ is the empirical class prior.

Combining between-class separation and within-class
dispersion gives
\begin{equation}
J_{\mathrm{CD}}(\bm{\theta};\mathcal{E})
=
D_B^2(\bm{\theta};\mathcal{E})
-
\lambda_W V_W(\bm{\theta};\mathcal{E}),
\label{eq:qml_class_discriminative_objective}
\end{equation}
where $\lambda_W\geq0$ controls the penalty on
within-class variation. Setting $\lambda_W=0$
recovers $J_H$.
The class discriminative objectives differ from
local QFI preservation because they explicitly
incorporate the class labels and the global
distribution of encoded quantum states. They
also differ from kernel alignment, which
optimizes pairwise similarities across the
training samples.

These objectives provide complementary ways
to investigate which properties of channel-dependent
quantum state geometry are relevant to learning.
We assess the effectiveness of these objectives using test classification performance rather than the optimized geometric quantities alone.

\section{Channel-Dependent Kernel Geometry}
\label{sec:kernel_geometry}

We now examine how a quantum channel modifies the geometry of the feature space used for kernel classification. The operator representation in \eqref{eq:qml_channel_kernel_metric} shows that the channel induces a positive semidefinite quadratic form on the traceless coordinates of the encoded states. We use this representation to characterize changes in the centered kernel matrix, class separation, and classification margins.

Fig.~\ref{fig:qml_geometry} illustrates the effect of isotropic and anisotropic quantum channels on the geometry of the encoded states. Isotropic depolarizing noise contracts the state representation uniformly, whereas anisotropic noise produces direction-dependent contraction. The figure also compares the resulting separation between the class average quantum states.

\subsection{Transformation of the Centered Kernel}

Consider a dataset of $N$ encoded states, and let $\bm{R}\in\mathbb{R}^{N\times8}$ contain their traceless operator coordinates as rows. The channel acts according to
\begin{equation}
\bm{r}_{\mathcal{E}}(\bm{x})
=
\bm{T}_{\mathcal{E}}\bm{r}(\bm{x})
+\bm{t}_{\mathcal{E}}.
\end{equation}
The corresponding Gram matrix is
\begin{equation}
\bm{K}_{\mathcal{E}}
=
\frac{1}{3}\bm{1}\bm{1}^{\mathsf T}
+
\left(
\bm{R}\bm{T}_{\mathcal{E}}^{\mathsf T}
+\bm{1}\bm{t}_{\mathcal{E}}^{\mathsf T}
\right)
\left(
\bm{R}\bm{T}_{\mathcal{E}}^{\mathsf T}
+\bm{1}\bm{t}_{\mathcal{E}}^{\mathsf T}
\right)^{\mathsf T}.
\end{equation}
Define the centered coordinate matrix
$\bm{R}_c=\bm{H}\bm{R}$.

\begin{proposition}\label{prop:channel_metric}
For any trace-preserving quantum channel with affine operator representation $(\bm{T}_{\mathcal{E}},\bm{t}_{\mathcal{E}})$, the centered Hilbert--Schmidt kernel satisfies
\begin{equation}
\boxed{
\widetilde{\bm{K}}_{\mathcal{E}}
=
\bm{R}_c
\bm{G}_{\mathcal{E}}
\bm{R}_c^{\mathsf T},
\qquad
\bm{G}_{\mathcal{E}}
=
\bm{T}_{\mathcal{E}}^{\mathsf T}
\bm{T}_{\mathcal{E}}.
}
\label{eq:qml_centered_kernel_general}
\end{equation}
\end{proposition}
\begin{proof}
Multiplication by $\bm{H}$ eliminates every term containing the constant vector $\bm{1}$ because $\bm{H}\bm{1}=\bm{0}$. The affine displacement $\bm{t}_{\mathcal{E}}$ therefore vanishes after centering, leaving
\begin{equation}
\widetilde{\bm{K}}_{\mathcal{E}}
=
\bm{H}\bm{R}
\bm{T}_{\mathcal{E}}^{\mathsf T}
\bm{T}_{\mathcal{E}}
\bm{R}^{\mathsf T}\bm{H}.
\end{equation}
Substituting $\bm{R}_c=\bm{H}\bm{R}$ gives \eqref{eq:qml_centered_kernel_general}.
\end{proof}

Proposition~\ref{prop:channel_metric} establishes that the centered quantum kernel depends on the channel through its action on traceless operator coordinates. In particular, affine displacements associated with nonunital channels do not affect the centered Gram matrix.

\subsection{Directional Contraction and Kernel Bounds}

Let $s_{\min}$ and $s_{\max}$ denote the smallest and largest singular values of $\bm{T}_{\mathcal{E}}$. Since
\begin{equation}
s_{\min}^2\bm{I}_8
\preceq
\bm{G}_{\mathcal{E}}
\preceq
s_{\max}^2\bm{I}_8,
\end{equation}
we obtain the following result.

\begin{proposition}
\label{prop:kernel_bounds}
For a fixed quantum feature map, the reference and noisy centered Gram matrices satisfy
\begin{equation}
\boxed{
s_{\min}^2\widetilde{\bm{K}}_0
\preceq
\widetilde{\bm{K}}_{\mathcal{E}}
\preceq
s_{\max}^2\widetilde{\bm{K}}_0.
}
\label{eq:qml_kernel_bounds}
\end{equation}
\end{proposition}
\begin{proof}
From Proposition~\ref{prop:channel_metric},
\begin{equation}
\widetilde{\bm{K}}_{\mathcal{E}}
= \bm{R}_c\bm{G}_{\mathcal{E}}\bm{R}_c^{\mathsf T}.
\end{equation}
Applying the spectral bounds on $\bm{G}_{\mathcal{E}}$ and using
$\widetilde{\bm{K}}_0=\bm{R}_c\bm{R}_c^{\mathsf T}$
establishes the result.
\end{proof}
For example, computational-basis dephasing $\mathcal Z_\eta$ preserves the two diagonal Gell-Mann coordinates~\citep{GellMann1962} and scales the six off-diagonal coordinates by $\eta$. Consequently, $s_{\min}{=}\eta$ and $s_{\max}{=}1$, giving $G_{\mathcal Z_\eta}{=}\operatorname{diag}(1,1,\eta^2,\ldots,\eta^2)$ in the corresponding basis. Thus, Proposition~\ref{prop:kernel_bounds} bounds the channel-induced kernel deformation between $\eta^2\widetilde K_0$ and $\widetilde K_0$.

For the depolarizing channel
\begin{equation}
    s_{\min}=s_{\max}=1-p,
\end{equation}
 and the inequalities reduce to the exact scaling identity in \eqref{eq:qml_depolarizing_centered}.
For anisotropic channels, the singular values generally differ. Consequently, the effect on the centered kernel depends on the orientation of the encoded state differences relative to the channel's contraction directions.
The bounds characterize the overall range of kernel deformation but do not determine whether classification improves or deteriorates. That question also depends on the class-label structure.

\subsection{Class Separation in the Channel-Induced Kernel}

Let $\bm{\mu}_{+}$ and $\bm{\mu}_{-}$ denote the mean traceless operator-coordinate vectors for the two classes, and define
\begin{equation}
\bm{\Delta}
=
\bm{\mu}_{+}-\bm{\mu}_{-}.
\end{equation}
The squared Hilbert--Schmidt separation of the class-conditioned mean states after the channel is
\begin{equation}
S_B^{\mathcal{E}}
=
\operatorname{Tr}
\left[
\left(
\bar{\rho}_{+,\mathcal{E}}
-
\bar{\rho}_{-,\mathcal{E}}
\right)^2
\right].
\end{equation}
Using the orthonormal operator representation gives
\begin{equation}
\boxed{
S_B^{\mathcal{E}}
=
\bm{\Delta}^{\mathsf T}
\bm{G}_{\mathcal{E}}
\bm{\Delta}.
}
\label{eq:qml_class_separation_metric}
\end{equation}
Thus, class separation depends on both the channel-induced quadratic form and the orientation of the difference between the class means.

The singular-value bounds imply
\begin{equation}
s_{\min}^2\|\bm{\Delta}\|_2^2
\leq
S_B^{\mathcal{E}}
\leq
s_{\max}^2\|\bm{\Delta}\|_2^2.
\label{eq:qml_class_separation_bounds}
\end{equation}

For a training set with $N_{+1}$ and $N_{-1}$ samples in the two classes, the centered label-kernel inner product satisfies
\begin{equation}
\left\langle
\widetilde{\bm{K}}_{\mathcal{E}},
\widetilde{\bm{Y}}
\right\rangle_F
=
\left(\frac{2N_{+1}N_{-1}}{N}\right)^{2}S_B^{\mathcal{E}},
\label{eq:qml_alignment_class_separation}
\end{equation}
which reduces to $(N^2/4)S_B^{\mathcal{E}}$ for balanced classes.

However, normalized kernel alignment also depends on the Frobenius norm of the complete centered Gram matrix. Maximizing class-mean separation alone therefore need not maximize normalized kernel alignment.

\subsection{Implications for Classification Margins}

The Hilbert--Schmidt kernel corresponds to a Euclidean feature representation of the density matrices in operator space. After removing the constant identity component, a channel transforms the feature coordinates according to
\begin{equation}
\bm{r}\longmapsto
\bm{T}_{\mathcal{E}}\bm{r}
+\bm{t}_{\mathcal{E}}.
\end{equation}
The affine displacement does not affect pairwise Euclidean distances. For a linearly separable training set, let $\gamma_0$ and $\gamma_{\mathcal{E}}$ denote the maximum geometric hard margins before and after the channel, respectively.

The maximum geometric margin equals half the minimum Euclidean distance between the convex hulls of the two classes. Applying the singular-value bounds to differences between points in these convex hulls gives
\begin{equation}
\boxed{
s_{\min}\gamma_0
\leq
\gamma_{\mathcal{E}}
\leq
s_{\max}\gamma_0.}
\label{eq:qml_margin_bounds}
\end{equation}
The bound remains valid when the channel collapses directions, provided the geometric margin is defined as half the minimum distance between the class convex hulls, with zero assigned when they intersect. For depolarization, both bounds coincide as
\begin{equation}
\gamma_{\mathcal{D}_p}
=
(1-p)\gamma_0.
\end{equation}
For anisotropic channels, the margin depends on the directions separating the class convex hulls. The singular values alone do not determine the resulting margin.

These results concern maximum hard margin geometric separation for a fixed feature map. The resulting quantum kernel is used for classification with a support vector machine (SVM)~\citep{Cortes1995}. The soft margin SVM used in our numerical experiments additionally depends on regularization and the distribution of individual samples.
Taken together, the results establish that the channel-induced quadratic form governs both kernel deformation and the geometry of class separation. Section~\ref{sec:discussion} uses this representation to explain why maximizing relative QFI preservation or class-mean distinguishability need not maximize kernel alignment or the classification performance of a kernel SVM.

\section{Numerical Results}
\label{sec:numerical_results}

We evaluate the relationship between channel-dependent quantum
information geometry and kernel classification using parameterized
qutrit feature maps. The experiments examine three questions:
whether channel-aware optimization improves classification,
whether local QFI preservation predicts learning performance, and
whether class discriminative state geometry provides a useful
alternative to kernel alignment.

We use the feature map and quantum channels defined in
Section~\ref{sec:problem}. Classification is performed using
support vector machines with the Hilbert--Schmidt quantum kernel.
We use a classical support vector machine with a Gaussian
radial basis function (RBF) kernel as a reference
classifier \citep{Scholkopf2002}.

\subsection{Channel Aware Quantum Kernel Learning}
\label{subsec:qml1_results}

We first compare fixed quantum feature maps, maps optimized
for the reference  channel, and maps optimized for the evaluation
channel. This experiment examines whether adapting the
representation to the channel improves classification.

The first experiment includes four synthetic classification
datasets, training sizes of $40$ and $80$ samples, and $20$
independent trials, giving $160$ paired cases, each with a
validation set of $80$ samples and a test set of $400$ samples.
The datasets are two moons with noise standard deviation $0.18$;
two concentric circles with noise standard deviation $0.10$ and
scale factor $0.48$; a Gaussian mixture with equiprobable labels,
class means $(\pm0.625,0)$, and shared covariance
$\bigl(\begin{smallmatrix}0.8&0.35\\0.35&0.8\end{smallmatrix}\bigr)$;
and a nonlinear dataset with raw inputs $\bm{u}$ uniform on
$[-1.5,1.5]^2$ and labels
$\operatorname{sign}[\sin(2.2u_1)+0.55(u_2^2-0.75)+\epsilon]$,
where $\epsilon\sim\mathcal{N}(0,0.12^2)$. All inputs are
standardized using training-set statistics. We evaluate the identity channel and
seven noisy channels: depolarizing with $p\in\{0.15,0.35\}$,
dephasing with $\eta\in\{0.85,0.5\}$, and mixed channels with
$p=0.25$, $\eta=0.5$, and $\lambda\in\{0.25,0.5,0.75\}$.
The $1120$ paired comparisons cover the seven noisy channels.
We use three optimization initializations per training condition. 

Feature map parameters are optimized using simultaneous
perturbation stochastic approximation (SPSA)~\citep{Spall1992}
to maximize the training-set centered alignment. A checkpoint is
retained whenever the validation alignment improves, and
optimization stops after $25$ consecutive iterations without
improvement or after $960$ iterations. The first initialization
is a common base map, and the other two add Gaussian
perturbations with standard deviation $0.2$, with weights
clipped to $[-3,3]$. The initialization with the highest
validation alignment is retained. For every quantum kernel, the
SVM parameter $C\in\{0.1,1,10,100\}$ is selected by validation
balanced accuracy, with the model fitted on the training data
only. The RBF baseline selects $C\in\{0.1,1,10,100\}$ and
$\gamma\in\{0.1,0.5,1,2\}$ in the same way.

\begin{table}[t]
\caption{Mean test balanced accuracy over $160$ cases and the seven noisy evaluation channels. The fixed quantum map uses untrained weights drawn independently for each case from $\mathcal{N}(0,0.55^2)$, with the constant-feature weights of $z_0$ and $z_1$ set to zero. The reference-trained map is trained under the identity channel, and the channel-aware map under the evaluation channel. The RBF result does not depend on the channel.}
\label{tab:qml1_accuracy}
\centering
\setlength{\tabcolsep}{8pt}
\begin{tabular}{lc}
\toprule
Feature map or classifier & Accuracy\\
\midrule
Fixed quantum map & 0.80891\\
Quantum map trained on the reference & 0.89658\\
Channel-aware quantum map & 0.89828\\
Classical RBF kernel & 0.90263\\
\bottomrule
\end{tabular}
\end{table}

Across the seven noisy evaluation channels, channel-aware
optimization achieves a mean test balanced accuracy of
$0.89828$, compared with $0.89658$ for reference-channel
optimization. Among the $1120$ paired comparisons,
channel-aware optimization improves classification in $400$
cases, performs worse in $299$ cases, and ties in $421$ cases,
of which $320$ are the depolarizing comparisons.

The channel-aware improvement is small and varies across
the evaluation conditions. Among the eight alignment-trained
maps, one trained under each channel, the map trained under the
evaluation channel gives the highest mean test balanced accuracy
only for dephasing with $\eta=0.5$ and the mixed channel with
$\lambda=0.5$. The map trained under the mixed channel with
$\lambda=0.5$ gives the highest mean accuracy on six of the eight
evaluation channels, including the identity. Within each
evaluation channel, the means of the eight maps differ by less
than $0.5$ percentage points, so these rankings are descriptive.
The classical RBF kernel achieves a higher mean balanced accuracy
than the channel-aware quantum kernels, by $0.435$ percentage
points, with a $95\%$ cluster-bootstrap confidence interval of
$[0.074,0.809]$ percentage points.

For depolarizing channels, reference-trained and channel-aware
feature maps produce identical classification results, and
all 320 corresponding paired comparisons are tied. This is
expected by construction: by
\eqref{eq:qml_depolarizing_centered}, the normalized centered
alignment objective is the same function of $\bm{\theta}$ under
the reference and depolarizing channels, so these comparisons do
not test channel adaptation.

The results therefore show a small average benefit from channel-aware optimization under anisotropic channels, but do not establish a consistent classification advantage. In particular, the effect of anisotropic channel contraction depends on the learned representation and the classification problem. Table~\ref{tab:qml1_accuracy} summarizes the mean test balanced accuracy for the fixed, reference-trained, and channel-aware quantum feature maps, together with the classical RBF SVM baseline.

\begin{figure}[t!]
\centering
\includegraphics[width=\columnwidth]{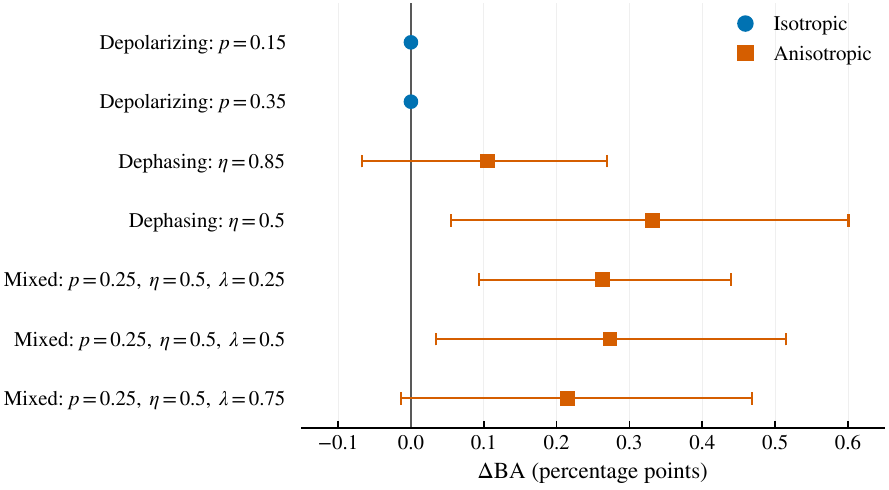}
\caption{Paired differences in test balanced accuracy between channel adapted and reference trained quantum kernel classifiers. Positive values indicate improved classification accuracy with channel-adapted training. Markers denote mean differences, and horizontal bars represent $95\%$ confidence intervals obtained from $5{,}000$ bootstrap resamples clustered by dataset, training size, and trial. Depolarizing channels produce identical classification accuracy, whereas anisotropic channels yield small positive mean differences with varying uncertainty.}
\label{fig:qml1_channel_adaptation}
\end{figure}
\begin{table*}[t]
\centering
\caption{Matched-channel QML-2 pilot results.
Entries are mean $\pm$ sample standard deviation over eight cases.
Relative QFI is evaluated on validation inputs, balanced accuracy
on test data, and centered target alignment on training data.
Identity and depolarizing rows of the mean and minimum relative
QFI objectives are initialization controls.
Depolarizing: $p=0.35$; dephasing: $\eta=0.5$;
mixed: $p=0.25$, $\eta=0.5$, $\lambda=0.5$.
Relative-QFI standard deviations displayed as zero are below
$1.1\times10^{-16}$.}
\label{tab:qml2_per_channel}
\small
\resizebox{\textwidth}{!}{%
\begin{tabular}{llcrrr}
\toprule
Training objective & Channel & $n$
& Mean relative QFI & Test balanced accuracy
& Centered target alignment \\
\midrule
Kernel alignment & Identity     & 8 & $1.00000\pm0.00000$ & $0.92200\pm0.03015$ & $0.72802\pm0.09918$ \\
                 & Depolarizing & 8 & $0.47830\pm0.00000$ & $0.92168\pm0.03176$ & $0.72802\pm0.09918$ \\
                 & Dephasing    & 8 & $0.61315\pm0.03805$ & $0.94146\pm0.02701$ & $0.76072\pm0.09447$ \\
                 & Mixed        & 8 & $0.54741\pm0.02363$ & $0.92985\pm0.02956$ & $0.74234\pm0.11935$ \\
\midrule
Combined         & Identity     & 8 & $1.00000\pm0.00000$ & $0.91077\pm0.04803$ & $0.51880\pm0.15375$ \\
                 & Depolarizing & 8 & $0.47830\pm0.00000$ & $0.91113\pm0.04251$ & $0.51858\pm0.15371$ \\
                 & Dephasing    & 8 & $0.69570\pm0.05575$ & $0.90410\pm0.05270$ & $0.51603\pm0.16397$ \\
                 & Mixed        & 8 & $0.57080\pm0.02151$ & $0.90826\pm0.03815$ & $0.52452\pm0.15445$ \\
\midrule
Minimum relative QFI
                 & Identity     & 8 & $1.00000\pm0.00000$ & $0.88156\pm0.06472$ & $0.28438\pm0.10700$ \\
                 & Depolarizing & 8 & $0.47830\pm0.00000$ & $0.85478\pm0.08119$ & $0.30065\pm0.10734$ \\
                 & Dephasing    & 8 & $0.61892\pm0.05234$ & $0.86646\pm0.07559$ & $0.23702\pm0.13002$ \\
                 & Mixed        & 8 & $0.55475\pm0.01973$ & $0.85353\pm0.08372$ & $0.26992\pm0.12676$ \\
\midrule
Mean relative QFI
                 & Identity     & 8 & $1.00000\pm0.00000$ & $0.86813\pm0.06866$ & $0.28818\pm0.11376$ \\
                 & Depolarizing & 8 & $0.47830\pm0.00000$ & $0.84275\pm0.07298$ & $0.28691\pm0.09213$ \\
                 & Dephasing    & 8 & $0.76467\pm0.06895$ & $0.87913\pm0.06671$ & $0.25879\pm0.07150$ \\
                 & Mixed        & 8 & $0.58254\pm0.02233$ & $0.85569\pm0.07474$ & $0.31344\pm0.10493$ \\
\bottomrule
\end{tabular}%
}
\end{table*}
Fig.~\ref{fig:qml1_channel_adaptation} compares the paired test balanced accuracy differences between channel-adapted and reference-trained feature maps. We observe identical classification accuracy under depolarizing noise for all $320$ paired evaluations. In contrast, channel adapted training produces positive mean differences under all five anisotropic channels, although the confidence intervals for dephasing with $\eta=0.85$ and for the mixed channel with $\lambda=0.75$ include zero. Over the $800$ anisotropic comparisons, the mean improvement is $0.238$ percentage points, with a $95\%$ cluster-bootstrap confidence interval of $[0.076, 0.408]$ percentage points, and channel adaptation improves accuracy in $400$ comparisons, reduces it in $299$, and ties in $101$. Including the $320$ depolarizing ties, the mean improvement over all $1120$ comparisons is $0.170$ percentage points, with a confidence interval of $[0.055, 0.291]$ percentage points.

\begin{figure*}[t!]
    \centering
    \subfloat[\label{fig:qml2_accuracy}]
    {\includegraphics[width=0.46\textwidth]{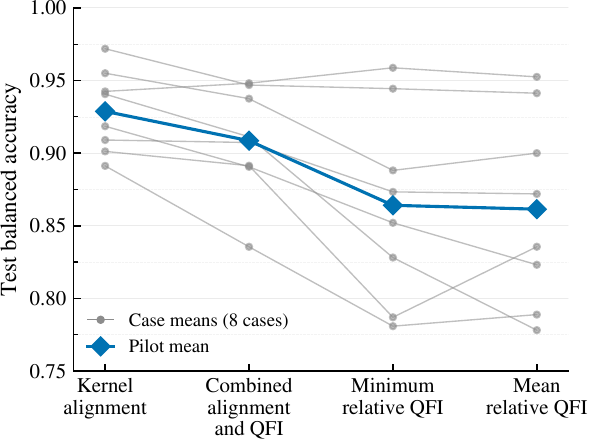}}
    \hfil
    \subfloat[\label{fig:qml2_qfi}]
    {\includegraphics[width=0.46\textwidth]{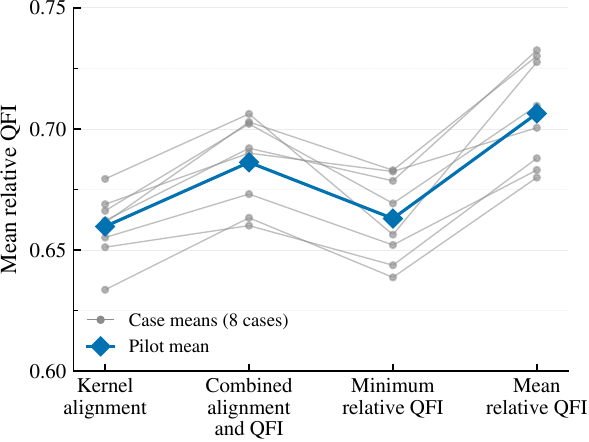}}
    \caption{Classification performance and relative QFI in the eight-case pilot. (a) Test balanced accuracy and (b) mean relative QFI for four training objectives. Cases comprise two datasets (moons and nonlinear), training sizes $40$ and $80$, and two trials. Grey lines connect the same case across objectives after equal averaging over four matched optimization and evaluation channels: identity, depolarizing ($p=0.35$), dephasing ($\eta=0.5$), and mixed ($p=0.25$, $\eta=0.5$, $\lambda=0.5$). Blue diamonds denote the eight-case mean. No confidence intervals are shown. Relative QFI is the saved validation-set mean eigenvalue of the channel-transformed input QFI matrix whitened by the reference input QFI matrix on its supported subspace. Mean QFI training gives the highest average relative QFI, whereas kernel-alignment training gives the highest average balanced accuracy in this experiment.}
    \label{fig:qml2_comparison}
\end{figure*}

\subsection{Local QFI Preservation and Classification}
\label{subsec:qml2_results}

We next examine whether preserving local quantum information improves classification. We compare feature maps optimized for kernel alignment, mean directional QFI preservation, minimum directional QFI preservation, and an equal-weight combination of kernel alignment and mean relative QFI. Table~\ref{tab:qml2_per_channel} reports the mean relative QFI, test balanced accuracy, and centered target alignment for each training objective and matched channel. The experiment used eight paired pilot cases with $240$ SPSA iterations per initialization. The results are exploratory because this budget does not establish optimization convergence.

Fig.~\ref{fig:qml2_comparison} shows four-channel averages, and
Table~\ref{tab:qml2_per_channel} reports each matched channel
separately. Averaged over the four channels, kernel alignment
gives the highest mean balanced accuracy of $0.9287$, with a mean
relative QFI of $0.6597$, whereas mean relative QFI training gives
a balanced accuracy of $0.8614$ and a relative QFI of $0.7064$.
These averages include the identity and depolarizing conditions,
where the relative QFI objectives are independent of
$\bm{\theta}$ and the QFI-trained maps therefore act as
initialization controls. Under these two channels, the combined
objective \eqref{eq:qml_combined_objective} reduces to
$J_{\mathrm{KA}}/4$ plus a constant for full-rank maps with
$g=1$, and among these maps it has the same maximizers as kernel
alignment. It nevertheless reaches a centered target alignment of only $0.519$, compared with
$0.728$, which is consistent with incomplete convergence within
the SPSA budget. The informative comparison is under dephasing
and the mixed channel. There, mean relative QFI training increases
relative QFI from $0.613$ to $0.765$ and from $0.547$ to $0.583$
compared with kernel alignment, whereas test balanced accuracy is
lower by $0.062$ and $0.074$, and centered target alignment
decreases from $0.761$ to $0.259$ and from $0.742$ to $0.313$.
The combined objective lies in between, with balanced accuracy
below kernel alignment by $0.037$ and $0.022$. We therefore
observe that preserving local QFI does not necessarily improve
classification performance. The individual case results also
show variation across the tested datasets, training sizes, and
trials.

Paired over the eight cases, the mean difference in test balanced
accuracy between mean relative QFI training and kernel alignment
is $-0.062$ under dephasing (paired-$t$ $95\%$ confidence interval
$[-0.112,-0.013]$) and $-0.074$ under the mixed channel
($[-0.129,-0.020]$). The accuracy is lower in seven and six of the
eight cases, respectively (exact two-sided sign tests, $p=0.070$
and $p=0.289$). The corresponding differences are $-0.075$
($[-0.120,-0.030]$) and $-0.076$ ($[-0.127,-0.025]$) for minimum
relative QFI training, and $-0.037$ ($[-0.072,-0.002]$) and
$-0.022$ ($[-0.042,-0.001]$) for the combined objective. The
intervals are not adjusted for multiple comparisons and treat the
cases as independent, although they come from only two datasets.
All objectives used the same budget of $240$ SPSA iterations per
initialization, without established convergence. We therefore
interpret these differences as pilot observations at a fixed
optimization budget, not as a ranking of the objectives.

These results show that higher relative QFI does not necessarily improve classification performance for the evaluated feature maps and learning tasks. Local sensitivity to changes in the classical input need not correspond to distinctions relevant to the class labels.
A diagnostic on a fixed, untrained feature map ($40$ nonlinear
training samples) illustrates that relative QFI does not reflect
the absolute scale of the encoding. Under dephasing with
$\eta=0.5$, multiplying $\bm{W}$ by $0.20$ increases mean relative
QFI from $0.579$ to $0.592$, whereas the median
$\operatorname{tr}\bm{F}_0$ decreases from $2.739$ to $0.219$ and
the normalized centered kernel norm
$\|\widetilde{\bm{K}}_{\mathcal{E}}\|_F/N$ decreases from $0.248$
to $0.031$. The minimum scale condition remains satisfied. Under
the same scaling, mean relative QFI increases from $0.530$ to
$0.577$ for the mixed channel and remains at $0.478$ for the
depolarizing channel. Classification accuracy was not evaluated
for the scaled maps.
Thus, relative QFI characterizes the effect of a quantum channel on local information geometry but does not, by itself, provide a sufficient objective for classification.
\begin{figure*}[!t]
\centering
\subfloat[\label{fig:qml_trace_distance}]
{\includegraphics[width=.84\textwidth]{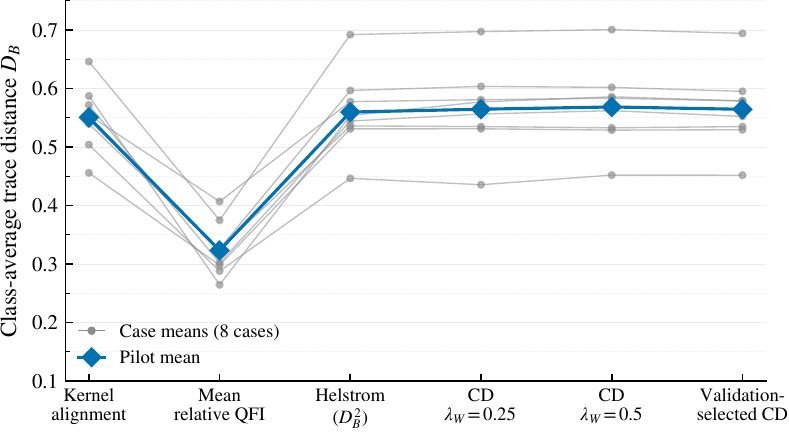}} \\
\vspace{-3mm}
\subfloat[\label{fig:qml_class_dispersion}]
{\includegraphics[width=.84\textwidth]{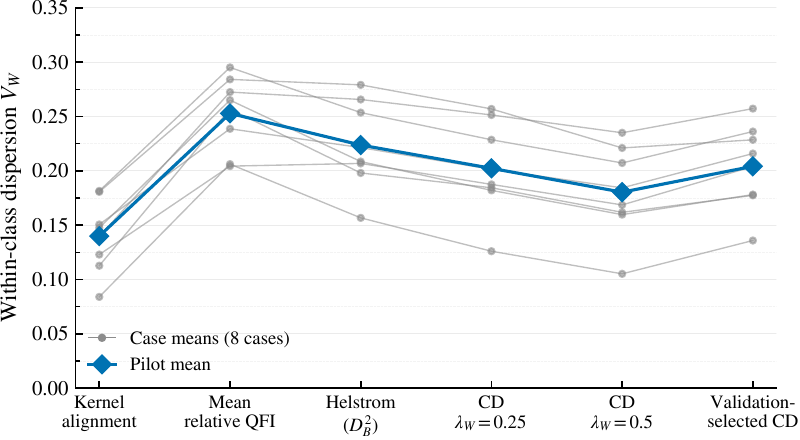}}\\
\vspace{-3mm}
\subfloat[\label{fig:qml_balanced_accuracy}]
{\includegraphics[width=.84\textwidth]{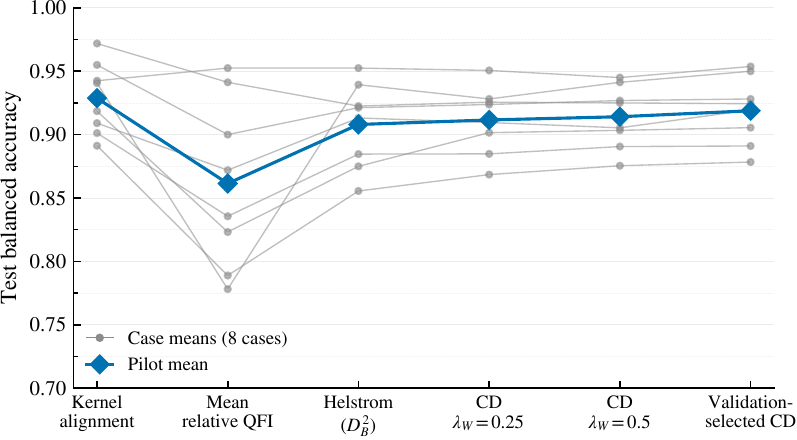}}
\caption{Class geometry and classification performance
in the eight-case pilot. (a) Class average trace distance,
(b) within-class Hilbert--Schmidt dispersion, and
(c) test balanced accuracy. Grey lines connect individual
cases across training objectives, and blue diamonds
indicate the pilot means.}
\label{fig:qml3_comparison}
\end{figure*}
\begin{table}[b]
\caption{Matched channel results.}
\label{tab:qml3_accuracy}
\centering
\setlength{\tabcolsep}{3pt}
\begin{tabular}{lcc}
\toprule
Training objective & Balanced accuracy & Mean $D_B$\\
\midrule
Kernel alignment & 0.92875 & 0.55069\\
Selected $J_{\mathrm{CD}}$ & 0.91883 & 0.56443\\
$J_{\mathrm{CD}}$, $\lambda_W=0.5$ & 0.91411 & 0.56844\\
$J_{\mathrm{CD}}$, $\lambda_W=0.25$ & 0.91156 & 0.56459\\
$J_H=D_B^2$ & 0.90799 & 0.55973\\
Mean QFI preservation & 0.86143 & 0.32315\\
\bottomrule
\end{tabular}
\end{table}

\subsection{Class Discriminative Quantum Geometry}
\label{subsec:qml3_results}

The class discriminative geometry experiment evaluates whether optimizing
global class distinguishability improves classification.
We compare kernel alignment, mean QFI preservation,
the squared class mean trace distance $J_H=D_B^2$,
and the regularized class discriminative objective
$J_{\mathrm{CD}}$. The experiment used eight paired cases, three optimization initializations, and $240$ SPSA iterations. We evaluate $\lambda_W\in\{0,0.25,0.5\}$ and select the regularization parameter using validation data.

Table~\ref{tab:qml3_accuracy} summarizes the matched channel pilot results for the different training objectives. The class discriminative objectives generally increase the trace distance between the class average quantum states compared with kernel alignment. However, this increase does not translate into higher test balanced accuracy. Kernel alignment achieves the highest mean classification accuracy among the tested objectives.

Fig.~\ref{fig:qml3_comparison} compares class average trace distance, within-class dispersion, and test balanced accuracy across the class-discriminative geometry experiment training objectives. The class-discriminative objective with $\lambda_W=0.5$ gives the largest mean trace distance of $0.5684$, compared with $0.5507$ for kernel alignment. However, kernel alignment produces the lowest within-class dispersion of $0.1399$ and the highest test balanced accuracy of $0.9287$. Validation-selected class-discriminative training improves accuracy relative to the Helstrom objective, from $0.9080$ to $0.9188$, but remains below kernel alignment. These pilot results indicate that increasing class average quantum state distinguishability does not necessarily improve SVM classification performance.

The eight cases comprise two datasets (moons and nonlinear), training sizes of $40$ and $80$, and two trials. Each case averages four matched optimization and evaluation channels: identity, depolarizing ($p=0.35$), dephasing ($\eta=0.5$), and mixed ($p=0.25$, $\eta=0.5$, $\lambda=0.5$).
Class average trace distance and within-class Hilbert--Schmidt dispersion are evaluated on training
states, whereas balanced accuracy is evaluated on test
data. The Helstrom objective maximizes $D_B^2$, while
class-discriminative training maximizes
$D_B^2-\lambda_W V_W$. Validation-selected
class-discriminative training chooses
$\lambda_W\in\{0,0.25,0.5\}$ using validation balanced
accuracy, with smaller values breaking ties. Test
results are not used for model selection. No confidence
intervals are shown in Fig.~\ref{fig:qml3_comparison}.

The class-discriminative objectives improve classification relative to mean QFI preservation. In particular, validation-selected $J_{\mathrm{CD}}$ improves mean balanced accuracy by $0.05740$, with a clustered 95\% confidence interval of $[0.02180,0.09763]$. 
However, kernel alignment achieves the highest observed mean balanced accuracy, $0.92875$, compared with $0.91883$ for validation-selected $J_{\mathrm{CD}}$. The pilot does not establish that this difference is statistically significant.

Maximizing the mean trace distance of the classes increases $D_B$ and therefore decreases the corresponding optimal Helstrom discrimination~\citep{Helstrom1976} error for equal
class priors. Nevertheless, the improvement in mean distinguishability of the classes does not translate directly into improved kernel SVM classification.
This distinction follows from the different quantities being optimized. The Helstrom bound~\citep{Helstrom1976} concerns optimal discrimination between class conditioned
mean quantum states, whereas the SVM operates on pairwise relationships between individual training
samples. The latter relationships are also reflected in the full centered Gram matrix.

Adding within class dispersion regularization improves classification relative to the unregularized Helstrom objective in this pilot. The regularized objective selected via validation improves balanced accuracy by $0.01084$. However, the small number of independent pilot cases limits the strength of this conclusion.

\subsection{Relationship Between Geometry and Learning}
\label{subsec:qml_geometry_learning}

We finally examine whether the geometric quantities predict the classification improvements observed in
the experiments. In the channel adaptation experiment, we consider the changes from the reference-trained to the channel-aware map over the $1120$ pairs of case and channel. The Pearson correlation~\citep{Pearson1895} between changes in training-set target alignment and changes in test balanced accuracy is $0.2070$. The corresponding correlations for mean and minimum relative QFI are $0.0277$ and $-0.0238$. In the class discriminative geometry pilot, the correlation between class average trace distance and test balanced accuracy is $0.409$ over $224$ combinations of case, channel, and objective. Relative to kernel alignment training, changes in $D_B$ have a correlation of $0.375$ with accuracy changes over $192$ combinations, compared with $0.602$ for changes in training-set alignment. These observations are not independent. The $1120$ pairs come from $160$ cases, and the pilot combinations come from eight cases and include equivalent objective variants. The correlations are therefore descriptive.

These associations are consistent with the mathematical distinction established in Section~\ref{sec:kernel_geometry}. The channel-induced quadratic form affects both class separation and
the complete kernel representation, but classification depends on more than the magnitude of a single
geometric quantity.
The results also agree with the identity for depolarizing channels, where normalized centered
kernel alignment is preserved. For anisotropic channels, the transformation is direction-dependent,
and the resulting learning performance depends on the orientation of the encoded representations
relative to the channel contraction directions.
 
Overall, the experiments show that preserving local QFI or increasing class mean distinguishability
does not guarantee improved quantum kernel classification. Channel-aware kernel alignment provides a small average improvement over reference channel training under anisotropic channels, but its mean accuracy remains below that of the classical RBF baseline by a larger margin than this improvement.

\section{Discussion}
\label{sec:discussion}

The theoretical and numerical results show that channel-dependent quantum information geometry affects quantum kernel classification through the transformation of the encoded state representation. The channel-induced matrix $\bm{G}_{\mathcal E}=\bm{T}_{\mathcal E}^{\mathsf T}\bm{T}_{\mathcal E}$ determines how different directions in the traceless operator space contribute to the Hilbert--Schmidt kernel. For depolarizing noise, this transformation is isotropic, and the centered Gram matrix undergoes uniform scaling. Consequently, normalized centered kernel alignment is preserved. In contrast, dephasing and mixed channels produce direction-dependent contraction, making the resulting kernel dependent on the orientation of the encoded states relative to the channel.

The channel adaptation experiment results agree with this distinction. Reference-trained and channel-adapted feature maps give identical classification accuracy under depolarizing noise across all $320$ paired comparisons. Under anisotropic channels, channel adaptation provides small positive mean improvements, although the gains vary across the evaluated conditions. Over the anisotropic channels, the mean improvement is $0.238$ percentage points, with a $95\%$ cluster-bootstrap confidence interval of $[0.076,0.408]$ percentage points. Including the $320$ depolarizing comparisons, which are tied by construction, the mean improvement is $0.170$ percentage points. Thus, adapting the feature map to the channel can improve classification, but the observed advantage is modest. The classical RBF kernel achieves a higher mean accuracy than the channel-aware quantum kernels, by $0.435$ percentage points ($95\%$ cluster-bootstrap confidence interval $[0.074,0.809]$), which exceeds the gain from channel adaptation.

The local QFI preservation experiment results indicate a distinction between preserving local quantum information and preserving information relevant to classification. The relative QFI objectives quantify local sensitivity after channel transformation relative to the reference QFI matrix. Under the identity and depolarizing channels, these objectives are independent of $\bm{\theta}$, so only the dephasing and mixed conditions test QFI-guided training. However, maximizing these quantities does not necessarily preserve the absolute separation of encoded states or the pairwise similarities needed for classification. Compared with kernel alignment, mean relative QFI training
raises relative QFI from $0.613$ to $0.765$ under dephasing and
from $0.547$ to $0.583$ under the mixed channel
(Table~\ref{tab:qml2_per_channel}), whereas its test balanced
accuracy is lower by $0.062$ and $0.074$, respectively. The
resulting accuracies, $0.879$ and $0.856$, are comparable to the
$0.868$ and $0.843$ of the initialization controls under the
identity and depolarizing channels. In this pilot, QFI-guided
training therefore shows no clear improvement over the untrained
map. The two objectives can disagree because they
optimize different local metrics. The Hilbert--Schmidt kernel
induces the local metric
$\bm{M}_{\mathcal{E}}(\bm{x})
=\bm{J}(\bm{x})^{\mathsf T}\bm{G}_{\mathcal{E}}\bm{J}(\bm{x})$,
with $\bm{J}=\partial\bm{r}/\partial\bm{x}$, since
$\|\rho_{\bm{\theta},\mathcal{E}}(\bm{x}+d\bm{x})
-\rho_{\bm{\theta},\mathcal{E}}(\bm{x})\|_{\mathrm{HS}}^2
=d\bm{x}^{\mathsf T}\bm{M}_{\mathcal{E}}(\bm{x})\,d\bm{x}
+O(\|d\bm{x}\|^3)$.
For pure reference states, $\bm{F}_0=2\bm{M}_0$, so the QFI
coincides with the local metric of the kernel. Under a channel,
the SLD QFI weights directions through the eigenvalues of the
mixed state, whereas the kernel weights them through
$\bm{G}_{\mathcal{E}}$. Relative-QFI preservation therefore
optimizes a different local metric from the one used by the
kernel, and does not by itself provide a sufficient criterion
for optimizing quantum kernel classifiers.

The class discrimination results indicate a related distinction for global state distinguishability. Maximizing the trace distance between class average quantum states reduces the corresponding Helstrom minimum-error probability for equal class priors. This probability is the minimum error of any classifier that
measures a single copy of $\rho_{\bm{\theta},\mathcal{E}}(\bm{x})$,
with $\bm{x}$ drawn from its class. The kernel SVM operates in a
different setting. Its decision function
$f(\bm{x})=\operatorname{Tr}[\bm{O}\rho_{\bm{\theta},\mathcal{E}}(\bm{x})]+b_0$,
with $\bm{O}=\sum_i \nu_i y_i\rho_{\bm{\theta},\mathcal{E}}(\bm{x}_i)$,
where $\nu_i$ and $b_0$ are the SVM dual coefficients and bias,
thresholds an expectation value, which requires many copies, and
its coefficients are determined by the pairwise kernel
representation of the individual training samples. The Helstrom
error therefore does not bound the SVM error, and the two
objectives need not agree. In the pilot, the class-discriminative objective with $\lambda_W=0.5$ achieves the largest mean trace distance of $0.5684$, but kernel alignment gives the highest test balanced accuracy of $0.9287$ and the lowest within-class dispersion of $0.1399$. Adding regularization of dispersion within classes improves classification relative to the unregularized Helstrom objective, but does not outperform kernel alignment.

These observations are consistent with the mathematical
relationship between class separation and kernel alignment.
For the Hilbert--Schmidt kernel, centered kernel alignment
depends on the encoded states only through their class means
and total covariance. With $\pi_c=N_c/N$ and
$\bm{\Sigma}=N^{-1}\bm{R}_c^{\mathsf T}\bm{R}_c$, the objective
in \eqref{eq:qml_alignment_objective} can be written exactly as
\begin{equation}
J_{\mathrm{KA}}(\bm{\theta};\mathcal{E})
=
\pi_{+1}\pi_{-1}\,
\frac{S_B^{\mathcal{E}}}
{\big\|\bm{T}_{\mathcal{E}}\bm{\Sigma}\bm{T}_{\mathcal{E}}^{\mathsf T}\big\|_F}
\label{eq:qml_alignment_closed_form}
\end{equation}
for any class balance. This follows from
$\langle\widetilde{\bm{K}}_{\mathcal{E}},\widetilde{\bm{Y}}\rangle_F
=(2N_{+1}N_{-1}/N)^2S_B^{\mathcal{E}}$,
$\|\widetilde{\bm{Y}}\|_F=4N_{+1}N_{-1}/N$, and
$\|\widetilde{\bm{K}}_{\mathcal{E}}\|_F
=N\|\bm{T}_{\mathcal{E}}\bm{\Sigma}\bm{T}_{\mathcal{E}}^{\mathsf T}\|_F$.
Kernel alignment is therefore the ratio of the between-class
Hilbert--Schmidt separation to the Frobenius norm of the total
scatter, which includes the within-class scatter. The
class-discriminative objective $J_{\mathrm{CD}}$ instead
measures separation by the trace distance and penalizes
within-class dispersion additively through $V_W$. Increasing
$D_B$ alone therefore need not increase $J_{\mathrm{KA}}$. For
depolarization, $\bm{T}_{\mathcal{E}}=(1-p)\bm{I}_8$ scales the
numerator and denominator identically, which recovers
\eqref{eq:qml_depolarizing_centered}. The channel-induced
quadratic form determines how the representation is deformed,
while the distribution of individual samples and their labels
determines whether that deformation benefits classification.

The numerical results are obtained using parameterized qutrit
feature maps and exact density matrix kernel evaluations.
The channel-adaptation experiment provides the broader
comparison across datasets, training sizes, trials, and
channel conditions. In contrast, the local QFI preservation
and class-discriminative geometry experiments use eight-case
pilots with $240$ SPSA iterations per initialization. These
pilots indicate differences between the tested objectives,
but the limited number of independent cases and the
optimization budget do not establish statistically robust
objective rankings or optimization convergence. Furthermore,
the exact kernel evaluations do not include finite-shot
measurement uncertainty.

Taken together, the results indicate that channel-dependent
geometry characterizes changes in quantum kernel
representations, but the choice of training objective remains
important. Kernel alignment directly incorporates the
class-label structure, whereas relative QFI and class average
trace distance measure different aspects of quantum-state
distinguishability. Kernel alignment achieved the highest
observed mean classification accuracy among the tested
objectives, although the class-discriminative pilot does
not establish its statistical superiority over
validation-selected class-discriminative training.

\section{Conclusion}
\label{sec:conclusion}

In this work, we investigated the relationship between
channel-dependent quantum information geometry and quantum
kernel classification using parameterized qutrit feature
maps. We characterized the transformation of Hilbert--Schmidt
kernels under quantum channels through the channel-induced
quadratic form $\bm{G}_{\mathcal E}$ and derived elementary
singular-value bounds on the centered Gram matrix, class
separation, and geometric classification margins. Depolarization preserves normalized
centered kernel alignment and yields a parameter-independent
relative QFI preservation objective, whereas anisotropic
channels modify the directional geometry of the representation.

The channel adaptation experiments showed a small average
improvement over reference-channel training of $0.238$ percentage
points under anisotropic channels and $0.170$ percentage points
when the depolarizing channels are included, while the mean
accuracy of the classical RBF baseline was $0.435$ percentage
points above that of the channel-aware quantum kernels. Exploratory experiments under anisotropic
channels indicated that improving relative QFI preservation
does not necessarily improve classification performance.
Class-discriminative training increased class average state
distinguishability, but did not consistently improve
classification relative to kernel alignment.

These findings separate local quantum information
preservation from the label-dependent geometry relevant to
kernel learning. Under depolarization, the relative QFI
objective is independent of $\bm{\theta}$, whereas normalized
centered kernel alignment equals its reference-channel value
and therefore still depends on $\bm{\theta}$. Relative QFI
alone therefore cannot determine kernel alignment. For the
evaluated qutrit feature maps, the pilot experiments further
indicate that neither relative QFI preservation nor
class average state distinguishability is a sufficient proxy
for kernel alignment, which supports choosing training
objectives that reflect the classification task.

\section*{Acknowledgments}

This work was supported by the Research Council of Norway. 
The authors used OpenAI ChatGPT-6 and Anthropic Claude Opus 5.6 for drafting, editing, and reviewing the manuscript.
The authors take full responsibility for the content of the paper.

\balance
\bibliography{berg}

\end{document}